# Quasi-reversible microprocessor using adiabatic superconducting devices

**Taiki Yamae[1,2]*, Nobuyuki Yoshikawa[2,3] & Naoki Takeuchi[3,4]***

**Conventional computers dissipate the energy supplied for logic operations due to the nonadiabatic switching of transistors. Reversible computing offers an alternative computing paradigm in which logic operations are performed in a reversible manner to suppress energy dissipation. However, conventional reversible circuit design incurs substantial spatiotemporal overhead associated with preserving and restoring garbage data. Here we report quasi-reversible circuit design as a practical approach to balancing energy efficiency and hardware complexity. In this design, reversible logic gates are used as building blocks to avoid large energy dissipation due to nonadiabatic switching, whereas garbage data are deliberately erased to reduce hardware complexity. We demonstrate an 8-bit quasi-reversible adder and a 1-bit quasi-reversible microprocessor using the adiabatic quantum-flux-parametron, an ultralow-power superconducting logic device. Numerical simulations indicate that the energy dissipation of the quasi-reversible adder can be reduced to 12% of that of a conventional adder at 1 GHz by adopting high-quality Josephson junctions. These results indicate the feasibility of ultralow-power quasi-reversible computing systems.**

Rapid growth in electricity demand for artificial intelligence[1,2] calls for drastic improvements in the energy efficiency of modern computing systems. According to Koomey's law, the energy efficiency of complementary metal–oxide–semiconductor (CMOS)-based computing systems has been continuously improving with decreasing supply voltages and transistor dimensions. However, this trend has slowed since the adoption of non-planar transistors[3], and a new paradigm is therefore required to meet the increasing electricity demand. Reversible computing[4,5] is one of the alternative computing technologies that may extend the trend described by Koomey's law[3,6]. In a reversible computer, all logic gates operate in a reversible manner, so the energy dissipation per computation decreases significantly as the switching behaviors of the gates approach adiabatic processes. Since Landauer's discussion on the relationship between logical and physical reversibility[7], various types of reversible computing schemes (e.g., Bennett clocking[8,9] and conservative logic[5]) and reversible logic elements (adiabatic/ballistic superconducting devices[10–14], adiabatic CMOS[15,16], nanomagnetic logic[17], and others[18]) have been proposed to build practical reversible computers.

Superconducting reversible circuits have been actively investigated because Josephson devices operate with extremely low bit energy $E_{\text{bit}}$ (defined as the energy required to store one bit of information) and short characteristic times $\tau$. In general, the energy dissipation per clock cycle of a reversible logic element is roughly given by[19,20] $\sim 2E_{\text{bit}} \times 2\tau \times f_{\text{op}}$, where $f_{\text{op}}$ is the operating frequency and $2\tau \times f_{\text{op}}$ denotes how closely the switching behavior approaches an adiabatic process. Assuming $E_{\text{bit}}$ equals $I_c\Phi_0$ ($I_c$: critical current of a Josephson junction; $\Phi_0$: flux quantum), the energy dissipation is only $\sim 8 \times 10^{-23}$ J for a typical parameter set[21] of $I_c = 50$ μA, $\tau \sim 0.2$ ps, and $f_{\text{op}} = 1$ GHz (in this study, we treat relatively low frequencies to discuss extremely low energy operations). This value corresponds to $\sim k_B T$ ($k_B$: Boltzmann constant; $T$: temperature) for an operating temperature of 4.2 K, indicating that Josephson devices serve as ideal physical platforms to maximize the energy benefits of reversible computing. So far, basic superconducting reversible gates have been reported[22–24]; however, scaling up superconducting reversible circuits remains a major challenge.

We have been developing superconducting reversible circuits using the adiabatic quantum-flux-parametron (AQFP)[13,20], which is an ultralow-power superconductor logic element based on the quantum flux parametron[11,25]. We proposed a reversible logic gate using AQFPs, referred to as the reversible quantum-flux-parametron (RQFP) gate[26,27], as a primary building block to design reversible circuits. Our numerical simulations[27,28] have clarified that the RQFP gate can perform logic operations in a reversible manner (i.e., without energy dissipation in the quasi-static limit), and that the minimum energy dissipation of an RQFP-based circuit is determined by the amount of erased garbage data[5,8], which are unnecessary for obtaining the desired computational results but are required to ensure logical and physical reversibility. Furthermore, we fabricated and experimentally demonstrated basic reversible circuits using RQFPs, such as a reversible full adder[23]. To build much more complex reversible circuits with RQFP gates, a practical design principle needs to be established, considering how to deal with garbage data with low energy and hardware costs.

[1]Global Research and Development Center for Business by Quantum-AI technology, National Institute of Advanced Industrial Science and Technology (AIST), Tsukuba, Ibaraki, Japan. [2]Institute for Multidisciplinary Sciences, Yokohama National University, Yokohama, Kanagawa, Japan. [3]Institute of Advanced Sciences, Yokohama National University, Yokohama, Kanagawa, Japan. [4]Department of Applied Physics, Graduate School of Engineering, Tohoku University, Sendai, Miyagi, Japan. *e-mail: t.yamae@aist.go.jp; naoki.takeuchi.b6@tohoku.ac.jp

In this study, we report quasi-reversible circuit design[29–31] as a practical design approach to scale up superconducting reversible circuits. AQFP-based circuits can include two types of irreversible processes: nonadiabatic switching[27] and data erasure[28,32]. A quasi-reversible circuit comprises RQFP gates to avoid nonadiabatic switching but allows data erasure. This is because the energy dissipation for data erasure ($= k_BT\ln2$) is much lower than that for nonadiabatic switching ($\gg k_BT$) and avoiding data erasure requires high additional energy and spatiotemporal costs. For instance, in Bennett clocking[8,9], all data are conserved and restored to original inputs by operating the entire circuit in reverse after obtaining calculation results, which, however, roughly halves throughput and requires complex clock signals; similarly, in garbage-less conservative logic[5], hardware and energy costs nearly double for data restoration. Therefore, quasi-reversible design achieves a favorable balance between energy efficiency and hardware complexity.

We present RQFP-based quasi-reversible logic gates as building blocks for quasi-reversible circuit design. Various types of quasi-reversible logic gates can be designed by applying constant inputs and logical negations to an RQFP gate, according to given logical functions. Also, unnecessary output ports are left open to erase garbage data. We design an 8-bit quasi-reversible ripple carry adder (RCA) using the quasi-reversible logic gates to verify the energy benefits of quasi-reversible circuits. Numerical simulations indicate that the energy dissipation of the quasi-reversible RCA with high-quality Josephson junctions is only 12% of that of a conventional design at 1 GHz, with an average energy dissipation per junction of $\sim k_BT$. Furthermore, we demonstrate a 1-bit quasi-reversible microprocessor to show that quasi-reversible circuit design is applicable to complex circuits including both combinational and sequential logic.

# Results

## Quasi-reversible circuit design

We clarify the differences of the concepts of irreversible (i.e., conventional), reversible, and quasi-reversible circuits. As conceptually shown in Fig. 1a, an irreversible logic gate (e.g., AND and majority gates) includes multiple inputs ($a$ through $c$) and a single output ($y$); thus, the input values cannot be uniquely determined from the output value, indicating logical irreversibility. According to Landauer’s discussion[7], logically irreversible circuits operate in a physically irreversible manner. In the case of an AQFP-based irreversible gate, physical irreversibility implies that, depending on the input combination, some of the AQFPs included in the gate undergo nonadiabatic switching during an excitation cycle (the potential energy landscape of each AQFP evolves between a single well and a double well)[19,27], as shown in Fig. 1b. This nonadiabatic switching dissipates heat ($Q$) nearly equal to the energy barrier height between the two logical states (0 and 1), which is much greater than $k_BT$. Therefore, the average energy dissipation per cycle of an irreversible logic gate is much greater than $k_BT$ (typically, $> 100k_BT$)[3,23,33], even though each AQFP is essentially a reversible element.

A reversible logic gate (Fig. 1c), such as a logic gate based on the billiard ball model[5] and the RQFP gate, implements a bijective mapping between its inputs ($a$, $b$, $c$) and outputs ($x$, $y$, $z$) and therefore exhibits logical reversibility. Furthermore, the reversible logic gate is designed to operate in a time-reversible manner to achieve physical reversibility. In the case of an RQFP gate, all AQFPs included in the RQFP gate operate adiabatically, as shown in Fig. 1d. Therefore, the energy dissipation per cycle of the RQFP gate can fall even below $k_BT$ with decreasing characteristic times of the AQFPs and/or operating frequencies[27]. A conventional issue of reversible logic gates is the generation of garbage data; in Fig. 1e, assuming only output $y$ is required, outputs $x$ and $z$ are also generated to keep logical and physical reversibility (i.e., $x$ and $z$ are garbage data). Our previous numerical simulations[28] have shown that, in the quasi-static limit, the erasure of garbage data in AQFP-based circuits dissipates heat equal to $k_BT\ln2$ per bit, consistent with Landauer’s principle[7]. In AQFP-based circuits, data erasure is performed by leaving open the output ports of the AQFPs carrying garbage data; as a result, the potential energy landscape of each data-erasing AQFP evolves symmetrically from a double well to a single well (Fig. 1f), thereby causing adiabatic free expansion[28]. This free expansion causes energy dissipation equal to $k_BT\ln2$. From the above, AQFP-based circuits can include two types of irreversible processes: nonadiabatic switching in irreversible logic gates and data erasure in reversible logic gates.

Figures 1g through 1i depict three types of design approaches using AQFP logic: irreversible, reversible, and quasi-reversible circuits. An irreversible circuit primarily comprises irreversible logic gates, so every logic gate (except for logically reversible gates such as buffers, inverters, and splitters) dissipates energy much greater than $k_BT$ per clock cycle on average. On the other hand, a reversible circuit comprises only reversible logic gates, so the energy dissipation per gate can fall even below $k_BT$, depending on operating frequencies. However, as can be expected from Fig. 1h, large-scale reversible circuits can include a great number of garbage data. In typical reversible circuit designs, all garbage data are conserved and restored to original inputs in a reversible manner, which, however, requires high energy and spatiotemporal costs at finite operating speed. Adiabatic CMOS and nanomagnetic logic-based reversible circuits[16,17] adopt Bennett clocking, in which garbage data are restored to original inputs by operating the entire circuit backward after obtaining calculation results. This scheme can avoid data erasure but nearly halves throughput and requires complex clocking schemes. In garbage-less conservative logic, garbage data are restored to original inputs by cascading an original circuit and its inverse network, which nearly doubles hardware and energy costs.

Importantly, the energy dissipation for nonadiabatic switching ($\gg k_BT$) is much larger than that for data erasure ($= k_BT\ln2$). Furthermore, reversible gates are not dissipation-free at finite operating frequencies[34]; as mentioned in the introduction, the energy dissipation of a single AQFP is $\sim k_BT$ for a 1 GHz operating frequency, meaning that just moving data can cost more than erasing data. Therefore, to enhance the energy efficiency of reversible computing at finite operating frequencies (especially in the GHz range), it is beneficial to (i) avoid nonadiabatic switching using reversible logic gates and (ii) erase garbage data immediately, rather than restoring them with additional processing. We refer to this design approach as quasi-reversible circuit design, conceptually illustrated in Fig. 1i. A quasi-reversible circuit comprises reversible logic gates, but all garbage data are erased immediately at the unnecessary output ports, thereby achieving a favorable balance in terms of both energy efficiency and hardware complexity.

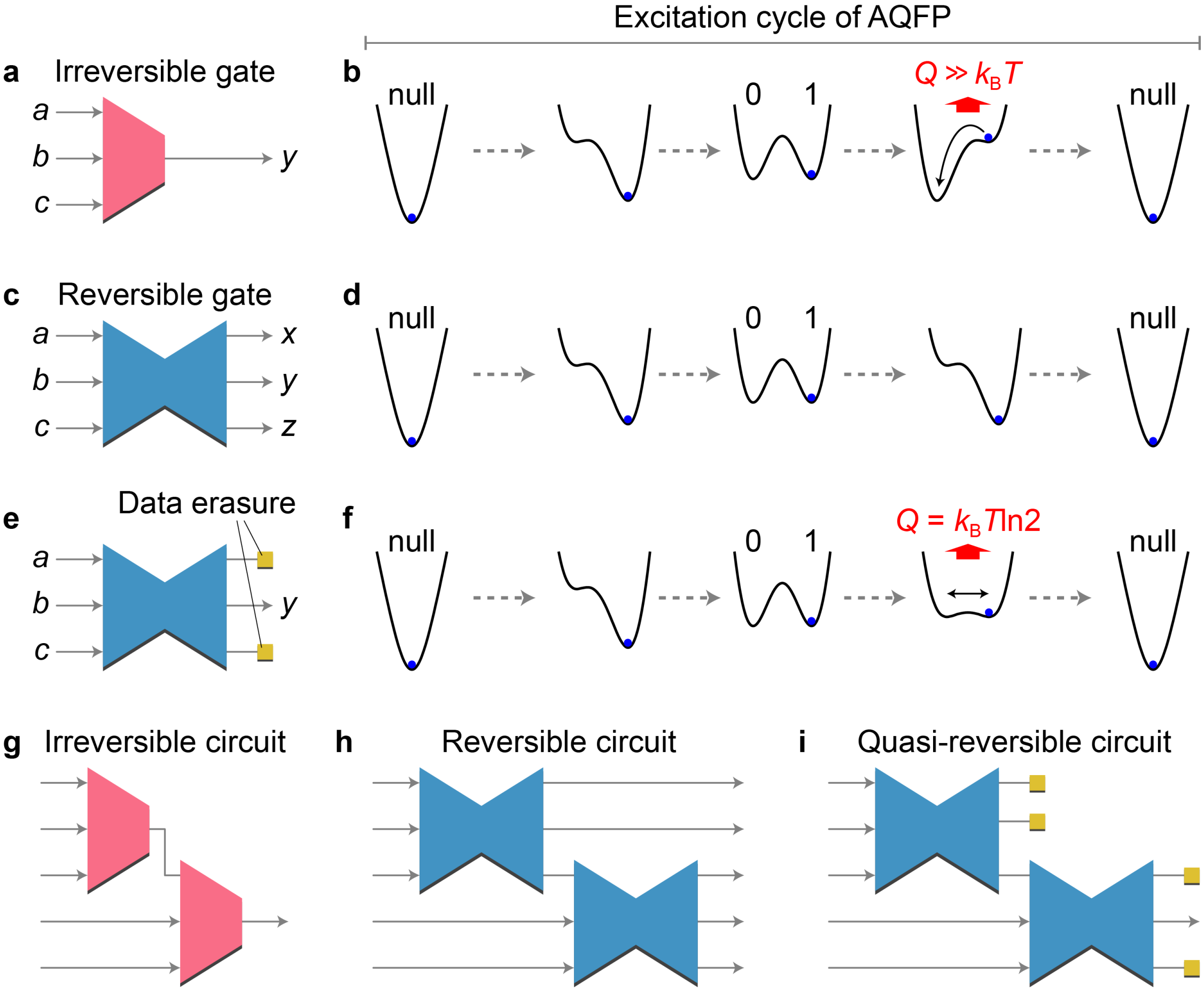

**Fig.1 Quasi-reversible circuit design.** **a** Concept of an irreversible logic gate (e.g., AND and majority gates). The irreversible gate includes multiple inputs ($a$ through $c$) and a single output ($y$), which results in logical and physical irreversibility. **b** Nonadiabatic switching appearing in irreversible logic gates, which dissipates heat ($Q$) much greater than $k_B T$. **c** Concept of a reversible logic gate (e.g., logic gate based on the billiard ball model and the RQFP gate). The reversible gate implements a bijective mapping between inputs ($a$ through $c$) and outputs ($x$ through $z$) and is designed to operate in a physically reversible manner. **d** Adiabatic switching appearing in reversible gates, dissipating no heat in the quasi-static limit. **e** Garbage data erasure. Assuming only output $y$ is required, the other two outputs from the reversible gate are unnecessary data (i.e., garbage data), which can be erased by leaving open the ports holding the garbage data. **f** Potential energy evolution during garbage data erasure, causing a dissipation of $k_B T \ln 2$ in the quasi-static limit. **g** Irreversible circuit design, primarily comprising irreversible logic gates. **h** Reversible circuit design, comprising only reversible logic gates. All outputs from each gate are conserved to achieve logical and physical reversibility, possibly generating a large number of garbage data that are restored to the original inputs with additional hardware costs. **i** Quasi-reversible circuit design. The circuit is designed with reversible logic gates, but all garbage data are erased immediately after being generated. At finite operating speed, conserving the garbage data can dissipate more energy than erasing the data; thus, quasi-reversible circuit design achieves a practical trade-off between energy efficiency and hardware complexity.

## Quasi-reversible logic gates

We design basic quasi-reversible logic gates based on RQFP gates toward building large-scale quasi-reversible circuits. Figure 2a illustrates a block diagram of an RQFP gate, which has three inputs ($a$, $b$, $c$) and three outputs ($x$, $y$, $z$). The RQFP gate is excited by paired AC excitation currents ($I_{x1}$ and $I_{x2}$) and a DC offset current ($I_d$, not shown in the figure)[35,36]. The RQFP gate comprises six AQFP cells (white boxes). Cells A through C represent three-output splitter (SPL) cells, each corresponding to the circuit shown in Fig. 2b. The SPL cell has three outputs of $x_s = a_s$, $y_s = \overline{a_s}$, and $z_s = a_s$ ($a_s$: input), where the presence or absence of the NOT operation is determined by the polarities of the coupling coefficients ($k_{outs1}$ through $k_{outs3}$) between the load inductor ($L_{qs}$) and output inductors ($L_{outs1}$ through $L_{outs3}$). Cells X through Z represent three-input majority (MAJ) cells, each corresponding to the circuit shown in Fig. 2c. The output of the MAJ cell is given by $x_m = a_m b_m + b_m c_m + c_m a_m$ ($a_m$ through $c_m$: inputs). By combining the SPL and MAJ cells, the RQFP gate implements the following logic functions: $x = \overline{a}b + bc + c\overline{a}$, $y = a\overline{b} + \overline{b}c + ca$, and $z = ab + b\overline{c} + \overline{c}a$. The mapping from the inputs to the outputs is bijective, i.e., the RQFP gate is logically reversible. Furthermore, since the SPL and MAJ cells essentially have the same basic circuit structure, the RQFP gate can operate in a time-reversible manner and is thus physically reversible. These features enable all AQFPs in the RQFP gate to operate adiabatically.

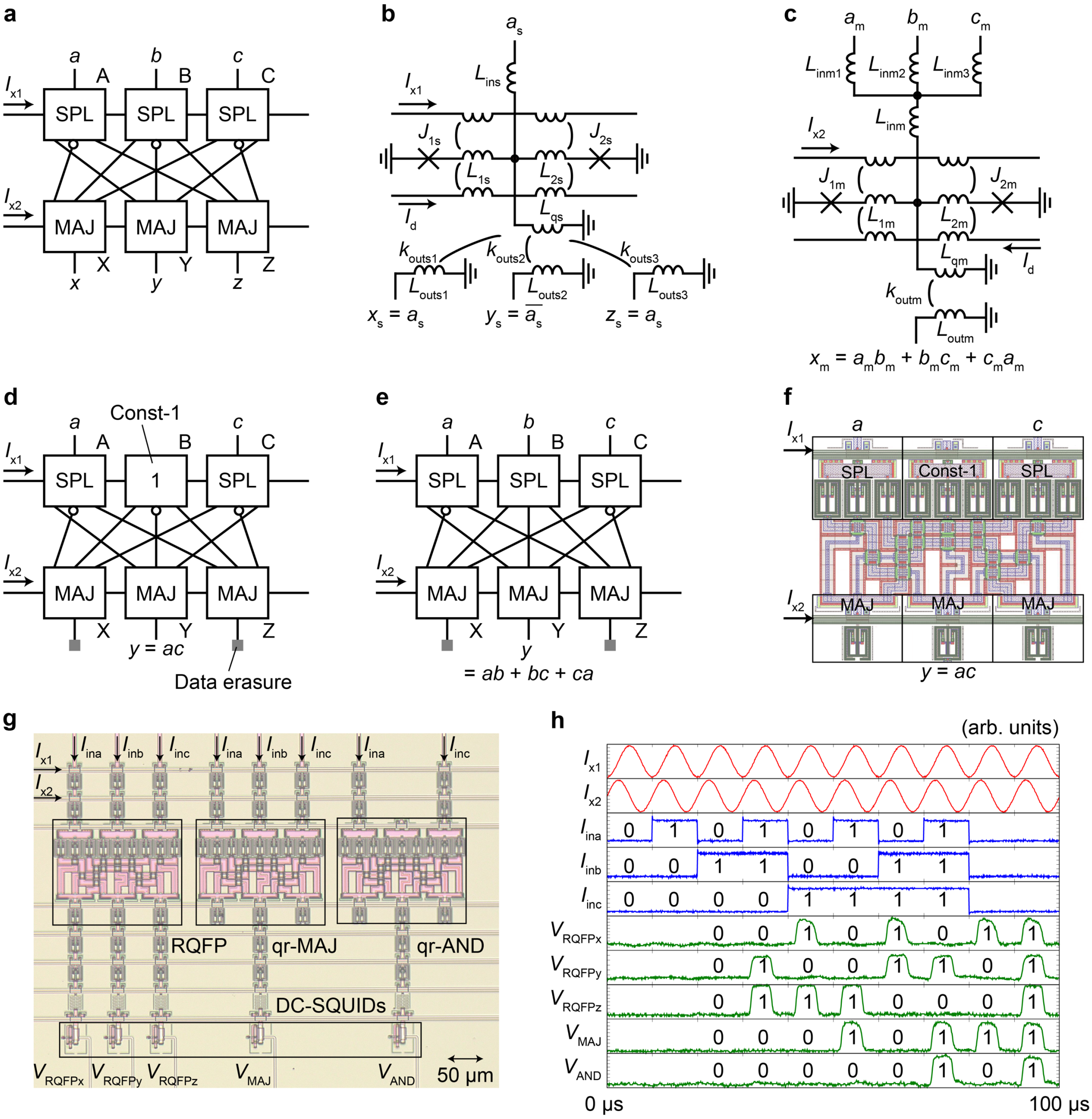

**Fig.2 Quasi-reversible logic gates.** **a** Block diagram of an RQFP gate, comprising six AQFPs (white boxes). Three of the AQFPs operate as three-output splitter (SPL) cells, and the others operate as three-input majority (MAJ) cells. **b** Schematic diagram of the SPL cell, the outputs of which are given by $x_s = a_s$, $y_s = \overline{a_s}$, and $z_s = a_s$ ($a_s$: input). $k_{outs1}$ and $k_{outs3}$ are positive, whereas $k_{outs2}$ is negative for the NOT operation. **c** Schematic diagram of the MAJ cell, the output of which is given by $x_m = a_m b_m + b_m c_m + c_m a_m$ ($a_m$ through $c_m$: inputs). **d** Block diagram of a quasi-reversible AND (qr-AND) gate, designed by replacing an AQFP (cell B) in the RQFP gate with a const-1 cell and erasing the garbage data from cells X and Z. **e** Block diagram of a quasi-reversible MAJ (qr-MAJ) gate, designed by removing a NOT operation of cell B in the RQFP gate and erasing the garbage data. **f** Layout of a qr-AND gate, the dimensions of which are 180 μm (horizontal) by 150 μm (vertical). **g** Micrograph of RQFP-based circuits, including an RQFP gate, a qr-MAJ gate, and a qr-AND gate. **h** Measurement waveforms of the RQFP-based circuits at 100 kHz.

The energy dissipation per cycle of the RQFP gate is roughly given by adding up $2I_c\Phi_0 \times 2\tau \times f_{op}$ for all AQFPs. The SPL and MAJ cells use 75 μA and 50 μA junctions, respectively, so the energy dissipation is estimated to be approximately $6 \times 10^{-22}$ J ~ $10k_BT$ at 1 GHz. More precisely, the energy dissipation was estimated to be $1.93 \times 10^{-21}$ J ≈ $33k_BT$ at 1 GHz by numerical simulations. In actual circuits, various parameters, such as $LI_c$ products and input signal amplitudes, affect the energy dissipation of AQFPs[37], which caused the discrepancy between the analytical estimation and simulation results.

Various quasi-reversible logic gates can be designed by fixing some of the inputs and adding/removing NOT operations in the RQFP gate, according to the desired logical functions. For instance, Fig. 2d illustrates a block diagram of a quasi-reversible AND (qr-AND) gate. Compared to Fig. 2a, cell B is replaced with a const-1 cell[38] (which always generates a logic 1), i.e., $b$ is fixed to 1, leading to $y = ac$. Unnecessary outputs ($x$ and $z$) are erased by leaving open the output ports of cells X and Z (gray squares represent data erasure). Similarly, a quasi-reversible MAJ (qr-MAJ) gate can be designed as shown in Fig. 2e, where the NOT operation of cell B is removed (i.e., $y = ab + bc + ca$) and ports $x$ and $z$ are left open (i.e., $x$ and $z$ are erased). Figure 2f shows the layout of the qr-AND gate for the AIST 10 $kA/cm^2$ Nb high-speed standard process (HSTP)[35], the dimensions of which are 180 μm (horizontal) by 150 μm (vertical).

The qr-AND and qr-MAJ gates are based on the RQFP gate. Ideally, none of the AQFPs in these gates undergoes nonadiabatic switching (Fig. 1b); thus, the minimum energy dissipation is given by the energy costs for erasing $x$ and $z$ (= $2k_BT\ln2$). However, this dissipation is much less than that for the RQFP gate operating at high frequencies (e.g., $33k_BT$ at 1 GHz) and can therefore be neglected in practice. Consequently, quasi-reversible logic gates achieve both high energy and hardware efficiencies; the energy dissipation is much less than that of irreversible logic gates (typically, $> 100k_BT$)[23,33], and no additional hardware or clocking schemes, such as Bennett clocking and conservative logic, are required.

It should be noted that in practice, weak coupling between MAJ cells in a quasi-reversible gate can cause slight nonadiabatic switching during data erasure, depending on the input combination. For instance, cells X and Z in the qr-AND gate switch adiabatically for $(a, c) \in \{(0, 0), (0, 1), (1, 0)\}$ but undergo slight nonadiabatic switching for $(a, c) = (1, 1)$ due to the weak unfavorable coupling between cells X through Z, therefore causing an additional dissipation of $\sim 10^{-22}$ J. This dissipation can be avoided by putting additional buffers after cells X and Z, as with the reversible flip-flop reported in the literature[28]. For simplicity, we omit these buffers and neglect this additional dissipation in later discussions on the ideal minimum energy dissipation.

We fabricated RQFP, qr-AND, and qr-MAJ gates using the HSTP and demonstrated them at 4.2 K in liquid helium. Figure 2g shows a micrograph of the circuits, which were powered and clocked in a four-phase clocking manner[35,36] using $I_{x1}$ and $I_{x2}$ with a phase separation of 90° and a DC offset current (not shown in the figure). $I_{ina}$ through $I_{inc}$ are the input currents to the circuits. $V_{RQFPx}$ through $V_{RQFPz}$ are the output voltages of the RQFP gate, and $V_{MAJ}$ and $V_{AND}$ are the output voltages of the qr-MAJ and qr-AND gates, respectively. The output voltages were generated using DC superconducting quantum interference devices (SQUIDs) coupled to AQFPs[13]. Figure 2h shows the measurement waveforms of the circuits at 100 kHz, demonstrating the correct logic operations of all circuits. The measured operating margins of $I_{x1}$ and $I_{x2}$ were 4.4 dB and 4.6 dB, respectively, for the RQFP gate; 4.9 dB and 4.7 dB, respectively, for the qr-MAJ gate; and 5.2 dB and 5.4 dB, respectively, for the qr-AND gate. These results indicate that RQFP-based logic gates operate with reasonably wide operating margins and can thus be used as building blocks for designing quasi-reversible circuits.

## Quasi-reversible adder

To clarify the energy benefits of the quasi-reversible circuit design, we designed 8-bit RCAs using irreversible and quasi-reversible design schemes and compared their energy dissipation. Figure 3a depicts a circuit diagram of the 8-bit quasi-reversible RCA, where $A_0$–$A_7$ and $B_0$–$B_7$ are the inputs, and $S_0$–$S_7$ and $C_{out}$ are the outputs. This RCA comprises eight quasi-reversible full adders (qr-FAs), each producing sum ($s$) and carry ($c_{out}$) outputs from three binary inputs ($a$ through $c$), as shown in the inset. The qr-FA includes two cascaded RQFP gates, and the outputs, other than $s$, of the second RQFP gate are erased with an energy dissipation of $2k_BT\ln2$. Consequently, the ideal minimum energy dissipation of the 8-bit quasi-reversible RCA is given by $16k_BT\ln2$.

Figure 3b shows the estimated energy dissipation of the 8-bit RCAs with irreversible and quasi-reversible designs as a function of operating frequency at 4.2 K. The numerical simulations were performed with JSIM_n[39], and the energy dissipation was calculated by integrating the products of the excitation currents and voltages across the current sources over time[33]. To reduce the calculation time, the simulations were performed at 0 K, i.e., thermal noise was not taken into account. Our previous study[21] has shown that the mean energy dissipation for adiabatic and nonadiabatic switching does not change with thermal noise. The energy dissipation for data erasure can be given by[28] $\alpha f_{op} + k_BT\ln2$ per bit, reaching $k_BT\ln2$ in the quasi-static limit. Although the coefficient $\alpha$ can change with $T$, we assumed the same value of $\alpha$ at 0 K and 4.2 K for simplicity. Consequently, the energy dissipation of the quasi-reversible design was estimated by adding the temperature-dependent contribution to data erasure ($16k_BT\ln2 \approx 6.4 \times 10^{-22}$ J at 4.2 K) to the calculation results at 0 K, and the energy dissipation of the irreversible design was assumed to be the same as the calculation results at 0 K. Moreover, the energy dissipation of AQFP-based circuits can vary with input data patterns[40], so each dissipation value in Fig. 3b is the average over ten input vectors (the same vectors used in the literature[40]).

The red and blue markers in Fig. 3b represent energy dissipation for irreversible and quasi-reversible designs, respectively, using the junction parameters for the HSTP. All Josephson junctions are unshunted (i.e., damping resistors are not added), so each junction has a high McCumber-Stewart parameter ($\beta_c$)[41,42] of ~190 and a short characteristic time of $\tau \sim 0.2$ ps. The energy dissipation of the quasi-reversible design decreases almost linearly with decreasing frequency, whereas that of the irreversible design saturates at $\sim 2 \times 10^{-19}$ J due to nonadiabatic switching. This indicates that all AQFPs, except for data erasing ones, in the quasi-reversible design operate adiabatically, and that the energy costs for data erasure are negligibly small at GHz-range frequencies. The energy dissipation of the quasi-reversible design is $9.21 \times 10^{-20}$ J per cycle at 1 GHz, which is 26% of that of the irreversible design.

The energy dissipation for adiabatic switching is proportional to the characteristic times of Josephson junctions, so we also estimated how the energy dissipation changes with junction quality improvements. High-quality Nb Josephson junctions have been developed for radio astronomy applications; for instance, Noguchi *et al.* have reported[43] 15 $kA/cm^2$ Nb junctions with a quality factor of $R_{sg}/R_n > 15$ ($R_{sg}$: sub-gap resistance; $R_n$: normal resistance), which is much higher than the junction quality of the HSTP (typically, $R_{sg}/R_n \sim 6$). Assuming this high-quality junction technology, the available $\beta_c$ value increases to ~890 with a much shorter characteristic time of $\tau \sim$ 0.08 ps for $R_{sg}/R_n = 15$ (see the Methods section for the estimation of $\beta_c$ and $\tau$ values). The orange and azure markers in Fig. 3b represent the energy dissipation of the irreversible and quasi-reversible RCAs, respectively, for $\beta_c \sim 890$. The energy dissipation of the irreversible design does not change much with the $\beta_c$ value because the energy dissipation for nonadiabatic switching is independent of characteristic times. On the other hand, the energy dissipation of the quasi-reversible design decreases significantly with increasing $\beta_c$ value from ~190 to ~890.

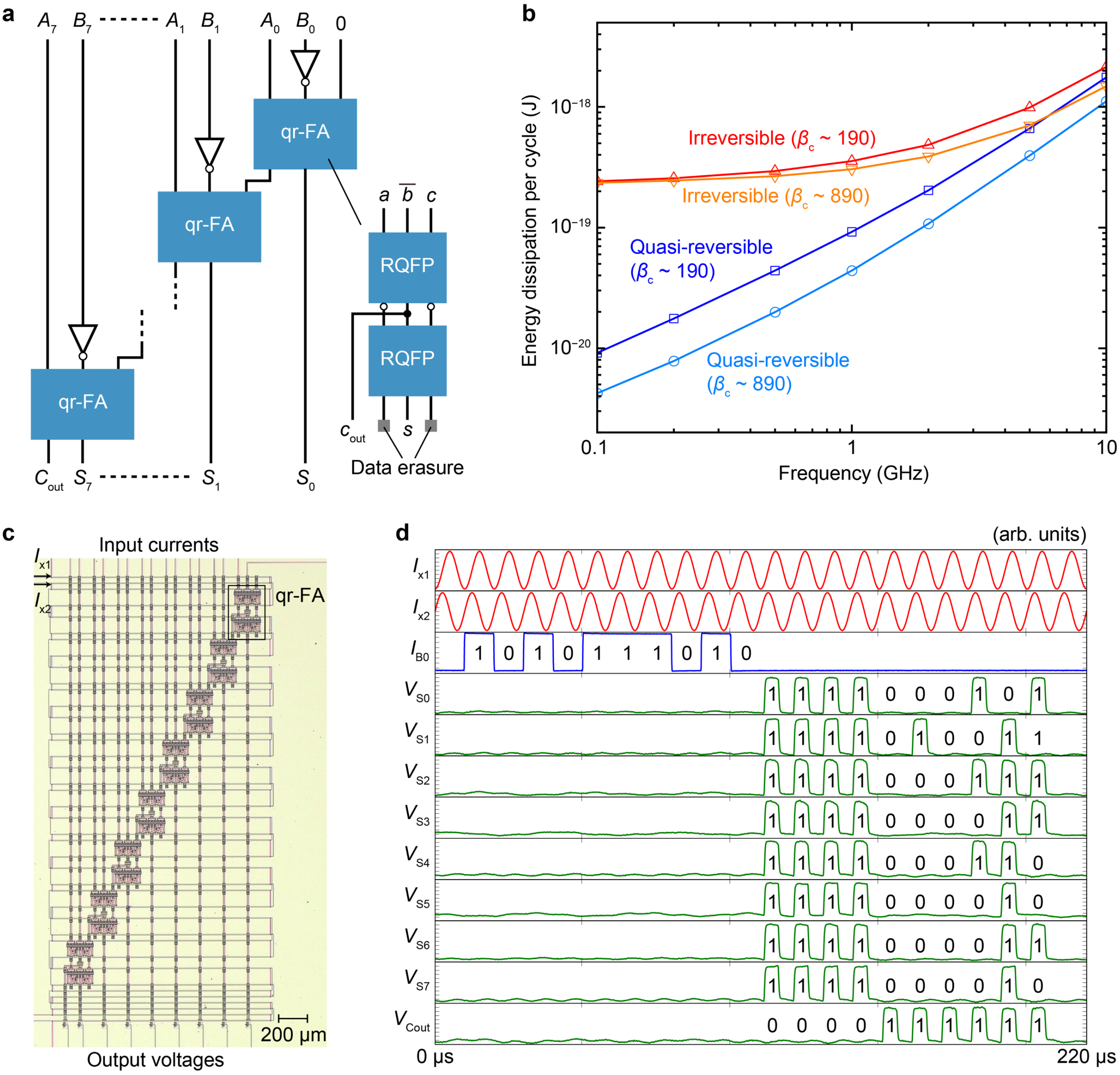

**Fig.3 8-bit quasi-reversible ripple carry adder (RCA).** **a** Block diagram, comprising eight quasi-reversible full adders (qr-FAs) in series. As shown in the inset, a qr-FA is composed of two RQFP gates, with two-bit garbage data erased at the second RQFP gate. **b** Numerical calculation results for the energy dissipation of 8-bit RCAs with quasi-reversible and irreversible designs as a function of the excitation current frequency. For a McCumber-Stewart parameter ($\beta_c$) of ~190, the energy dissipation of the quasi-reversible design is lower than that of the irreversible design in the entire frequency range. The energy dissipation of the quasi-reversible design can be significantly reduced by increasing the $\beta_c$ value from ~190 to ~890. **c** Micrograph of an 8-bit quasi-reversible RCA for $\beta_c$ ~ 190. **d** Measurement waveforms of the 8-bit quasi-reversible RCA at 100 kHz. $I_{B0}$ is the input current for the least significant bit of input B. $V_{S0}$ through $V_{S7}$ and $V_{Cout}$ are the output voltages for sum and carry outputs, respectively.

The above results indicate that the energy dissipation of AQFP-based circuits can be reduced remarkably by adopting quasi-reversible circuit design and high-quality junction processes. In Fig. 3b, the energy dissipation of the quasi-reversible design for $\beta_c \sim 890$ is $4.41 \times 10^{-20}$ J per cycle at 1 GHz, corresponding to only 12% of that of the irreversible design for $\beta_c \sim 190$. The energy benefits of quasi-reversible design increase with lowering operating frequency because the energy costs for nonadiabatic switching are dominant at low frequencies in irreversible circuits. The quasi-reversible RCA includes 896 Josephson junctions, so the energy dissipation per junction at 1 GHz is $1.03 \times 10^{-22}$ J ($\approx 1.8k_BT$) and $4.92 \times 10^{-23}$ J ($\approx 0.85k_BT$) for $\beta_c$ of ~190 and ~890, respectively, which are much less than the bit energy (e.g., $I_c\Phi_0 \approx 1.03 \times 10^{-19}$ J for $I_c = 50$ μA), i.e., most of the work performed by power supplies

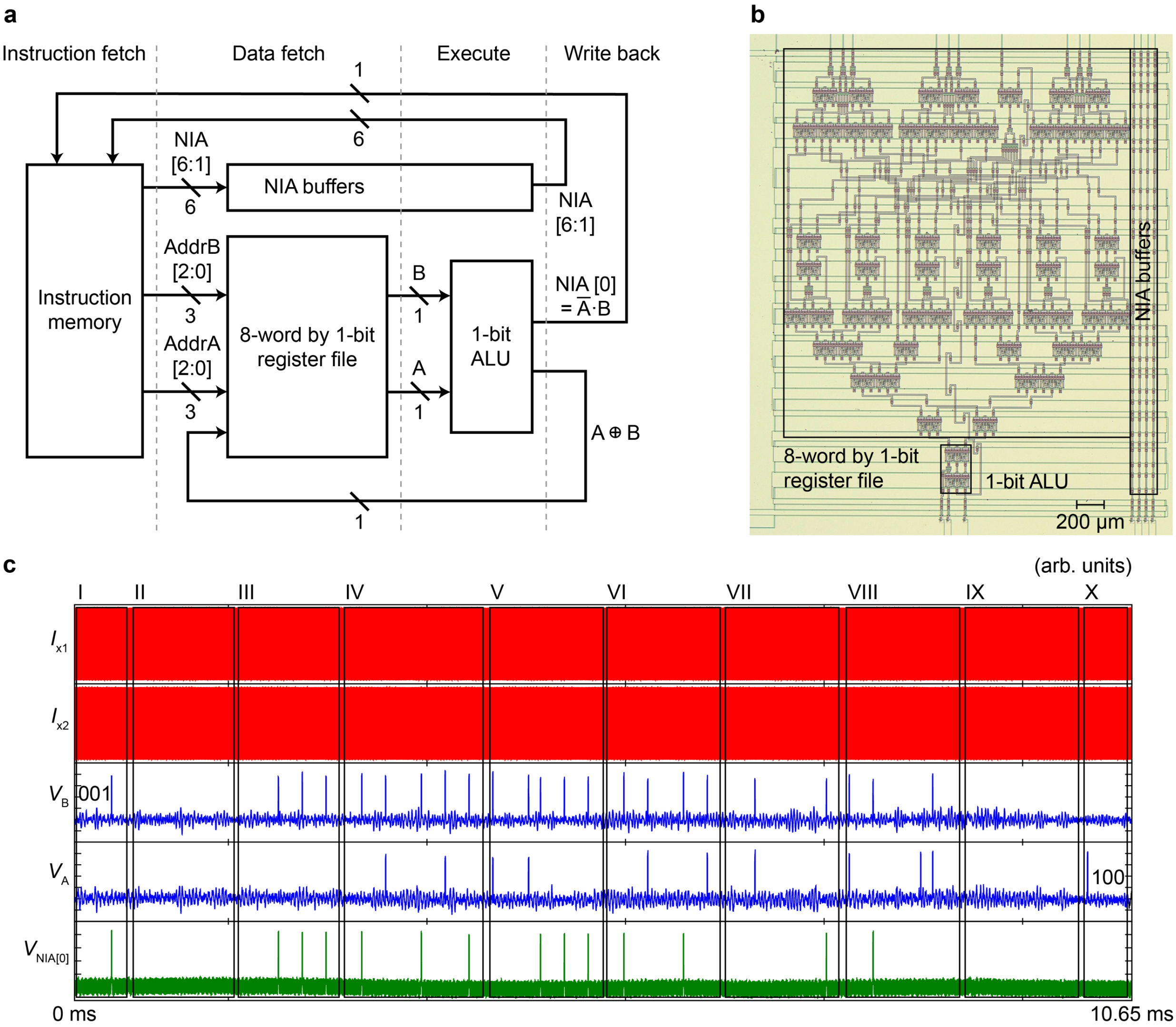

**d**

| I: start | II: comp_r5r6 | III: comp_r6r7_1 | IV: swap_r6r7 | V: comp_r5r6 | VI: swap_r5r6 | VII: comp_r6r7_2 | VIII: comp_r5r6 | IX: comp_r6r7_1 | X: end |
| --- | --- | --- | --- | --- | --- | --- | --- | --- | --- |
| move r5, r0<br>move r6, r0<br>move r7, r1 | move r4, r0<br>move r2, r5<br>move r3, r6<br>slt r2, r2, r3<br>blt r0, r2, swap_r5r6 | move r2, r6<br>move r3, r7<br>slt r2, r2, r3<br>blt r0, r2, swap_r6r7 | move r4, r1<br>move r2, r6<br>move r6, r7<br>move r7, r2<br>blt r0, r4, comp_r5r6 | move r4, r0<br>move r2, r5<br>move r3, r6<br>slt r2, r2, r3<br>blt r0, r2, swap_r5r6 | move r4, r1<br>move r2, r5<br>move r5, r6<br>move r6, r2 | move r2, r6<br>move r3, r7<br>slt r2, r2, r3<br>blt r0, r2, swap_r6r7<br>blt r0, r4, comp_r5r6 | move r4, r0<br>move r2, r5<br>move r3, r6<br>slt r2, r2, r3<br>blt r0, r4, swap_r5r6 | move r2, r6<br>move r3, r7<br>slt r2, r2, r3<br>blt r0, r2, swap_r6r7<br>blt r0, r4, comp_r5r6 | move r5, r5<br>move r6, r6<br>move r7, r7 |
| set r5–r7 to “001” | compare r5 and r6 | compare r6 and r7 | swap r6 and r7 | compare r5 and r6 | swap r5 and r6 | compare r6 and r7 | compare r5 and r6 | compare r6 and r7 | r5–r7: “100” |

**Fig.4 1-bit quasi-reversible microprocessor. a** Block diagram of a quasi-reversible microprocessor with an instruction memory. The microprocessor comprises an 8-word by 1-bit register file, a 1-bit arithmetic logic unit (ALU), and next-instruction-address (NIA) buffers, adopting a one-instruction-set Turing-complete architecture based on the “subtract and branch if negative” (SUBNEG) instruction. The microprocessor sequentially calculates the NIA by combining NIA[6:1] from the instruction memory and NIA[0] = $\overline{A} \cdot B$ from the ALU (A and B: operands), thereby running a program stored in the instruction memory. **b** Micrograph of the microprocessor chip. **c** Measurement waveforms of the microprocessor running a descending-order sorting program, where $I_{x1}$ and $I_{x2}$ are 100-kHz excitation currents, $V_A$ and $V_B$ are the output voltages from the register file, and $V_{NIA[0]}$ is the output voltage from the ALU. In the experiments, the behaviors of the instruction memory and NIA buffers were emulated by a pattern generator, i.e., the addresses for A and B (AddrA and AddrB) were sequentially provided to the register file in a predetermined order. **d** Description for each stage in the descending-order sorting program. Registers r5 through r7 are initially set to 001 at stage I and are sorted in the following stages, finally being set to 100.

on the quasi-reversible RCA is returned to the power supplies, whereas all work performed by power supplies is dissipated in conventional single-flux-quantum logic families[44,45].

To verify the feasibility of RQFP-based quasi-reversible circuits, we fabricated an 8-bit quasi-reversible RCA chip (Fig. 3c) using the HSTP and demonstrated the chip at 4.2 K in liquid helium. Figure 3d shows the measurement waveforms of the quasi-reversible RCA chip at 100 kHz. $I_{B0}$ is the input current for the least significant bit of input B [i.e., $B_0$ in Fig. 3a], $V_{S0}$ through $V_{S7}$ are the output voltages representing the summation [i.e., $S_0$ through $S_7$ in Fig. 3a], and $V_{Cout}$ is that representing the carry-out [i.e., $C_{out}$ in Fig. 3a]. The quasi-reversible RCA chip operated correctly for the ten input vectors[40] with sufficiently wide operating margins of 5.8 dB and 4.9 dB for $I_{x1}$ and $I_{x2}$, respectively.

## Quasi-reversible microprocessor

Finally, we demonstrate a 1-bit quasi-reversible microprocessor to clarify that quasi-reversible circuit design is scalable to complex circuits including both combinational and sequential logic. Figure 4a shows a block diagram of the microprocessor together with an instruction memory. To simplify hardware design, we adopted a one-instruction-set Turing-complete architecture based on the “subtract and branch if negative” (SUBNEG) instruction[46,47]. This microprocessor comprises an 8-word by 1-bit register file, a 1-bit arithmetic logic unit (ALU), and next-instruction-address (NIA) buffers. At the instruction fetch stage, the processor fetches a 12-bit instruction from the instruction memory, including a 3-bit address for operand A (AddrA), that for operand B (AddrB), and the six most significant bits of the 7-bit NIA (i.e., NIA[6:1]). At the data fetch stage, the register file fetches operands A and B in accordance with AddrA and AddrB, and the ALU performs A – B at the execute stage. Since both A and B are 1-bit operands, the subtraction yields a sign bit of $\overline{\mathrm{A}} \cdot \mathrm{B}$ and a difference bit of $\mathrm{A} \oplus \mathrm{B}$. $\mathrm{A} \oplus \mathrm{B}$ is written back to the register at AddrA, and $\overline{\mathrm{A}} \cdot \mathrm{B}$ is supplied as NIA[0], i.e., NIA[0] is set to 1 for $\mathrm{A} < \mathrm{B}$ and set to 0 otherwise. Consequently, the full NIA is determined by combining NIA[6:1] passing through the NIA buffers and NIA[0] from the ALU. In this way, the processor sequentially runs a program stored in the instruction memory.

Figure 4b shows a micrograph of the quasi-reversible microprocessor, which was designed using RQFP and quasi-reversible logic gates and fabricated with the HSTP. The microprocessor comprises 1722 Josephson junctions, except for peripheral circuits such as readout SQUIDs. The microprocessor erases 90 bits of garbage data per excitation cycle, resulting in the ideal minimum energy dissipation of $90k_\mathrm{B}T\ln 2 \approx 3.6 \times 10^{-21}$ J per cycle at 4.2 K in the quasi-static limit. To simplify the measurement procedure, we focused on the verification of the register file and ALU, so the behaviors of the instruction memory and NIA buffers were emulated by a pattern generator at room temperature. The pattern generator provided AddrA and AddrB to the register file in the predetermined order, and the outputs from the register file and ALU (A, B, and NIA[0]) were observed using low-noise amplifiers at every cycle.

Figure 4c shows the measurement waveforms of the microprocessor running a descending-order sorting program with 100-kHz excitation currents ($I_{\mathrm{x1}}$ and $I_{\mathrm{x2}}$), where $V_\mathrm{A}$, $V_\mathrm{B}$, and $V_{\mathrm{NIA[0]}}$ are the output voltages representing A, B, and NIA[0], respectively. Figure 4d describes program stages I to X in Fig. 4c using MIPS-style instructions, where r0 and r1 are zero and one registers, respectively (write-back operations to r0 and r1 are ignored), and r2 through r7 are temporary registers. Each MIPS-style instruction comprises one or more SUBNEG instructions (see the Methods section for details); for instance, “slt r2, r2, r3” is executed by “subneg r2, r3,” followed by either “subneg r2, r2” or “subneg r0, r0,” depending on the sign of the subtraction result. Initially, r2 through r7 are reset to 0s before stage I. At stage I, r5 through r7 are set to “001,” and r6 and r7 are swapped at stage IV, following register comparison at stages II and III. Then, r5 and r6 are swapped at stage VI after comparing r5 and r6 at stage V. Finally, the correct outputs of “100” are generated at stage X, following register comparison at stages VII through IX. The microprocessor correctly executed the supplied instruction sequence with reasonably wide operating margins of 6.9 dB and 6.4 dB for $I_{\mathrm{x1}}$ and $I_{\mathrm{x2}}$, respectively.

# Conclusions

We reported quasi-reversible circuit design as a scalable approach towards large-scale AQFP-based reversible computing. Unlike conventional reversible circuit design, quasi-reversible circuit design deliberately allows garbage data erasure while suppressing nonadiabatic switching through the use of reversible logic gates. We developed quasi-reversible logic gates using AQFPs, including qr-AND and qr-MAJ gates, and demonstrated an 8-bit quasi-reversible adder. Numerical simulations indicate that quasi-reversible circuit design, combined with high-quality Josephson junction technology, reduces the energy dissipation of the adder to 12% of that of a conventional design at 1 GHz, with an average energy dissipation per junction of the order of $k_\mathrm{B}T$. Furthermore, we experimentally verified the operation of a 1-bit quasi-reversible microprocessor using a sorting program. These results suggest that deliberately allowing information erasure, rather than pursuing complete reversibility, can be an effective strategy for realizing energy-efficient computing systems at finite operating frequencies.

# Methods

## Circuit design

The RQFP and quasi-reversible logic gates were designed using unshunted Josephson junctions with critical currents of 50–75 μA. The inductances of the AQFPs were designed through parameter extraction with InductEx[48].

## Junction parameters

The McCumber-Stewart parameter ($\beta_\mathrm{c}$) and characteristic time ($\tau$) of an unshunted Josephson junction are given by[20] $\beta_\mathrm{c} = 2\pi(R_{\mathrm{sg}}A)^2 C_\mathrm{s} J_\mathrm{c}/\Phi_0$ and $\tau = \tau_\mathrm{p}/\beta_\mathrm{c}^{0.5}$, respectively, where $R_{\mathrm{sg}}$ is the sub-gap resistance, $A$ is the junction area, $C_\mathrm{s}$ is the junction capacitance per area, $J_\mathrm{c}$ is the critical current density, and $\tau_\mathrm{p}$ is the plasma oscillation period, a process-specific parameter, given by $\tau_\mathrm{p} = (2\pi\Phi_0 C_\mathrm{s}/J_\mathrm{c})^{0.5}$. Moreover, the estimated maximum operating frequency ($f_{\mathrm{max}}$) of an AQFP using such junctions is given by[37] $f_{\mathrm{max}} = [2\tau_\mathrm{p}(\beta_\mathrm{c}^{-0.5} + \beta_\mathrm{c}^{0.5})]^{-1}$. For the HSTP, $J_\mathrm{c} = 10\ \mathrm{kA/cm^2} = 100\ \mathrm{\mu A/\mu m^2}$, $C_\mathrm{s} = 0.064\ \mathrm{pF/\mu m^2}$, and $R_{\mathrm{sg}}A = 100\ \Omega\cdot\mathrm{\mu m^2}$. For the high-quality 15-$\mathrm{kA/cm^2}$ process[43], $J_\mathrm{c} = 15\ \mathrm{kA/cm^2} = 150\ \mathrm{\mu A/\mu m^2}$, $C_\mathrm{s} = 0.0675\ \mathrm{pF/\mu m^2}$, and $R_{\mathrm{sg}}A = 170\ \Omega\cdot\mathrm{\mu m^2}$, which was estimated as $15R_\mathrm{n}A$ (the normal resistance, $R_\mathrm{n}$, is 17 Ω for a 100 μA junction). The $C_\mathrm{s}$ values were estimated using an experimental equation reported in the literature[49]. These parameter sets result in $\beta_\mathrm{c} \approx 194$, $\tau \approx 0.21$ ps, and $f_{\mathrm{max}} \approx 12$ GHz for the HSTP; $\beta_\mathrm{c} \approx 889$, $\tau \approx 0.081$ ps, and $f_{\mathrm{max}} \approx 6.9$ GHz for the 15-$\mathrm{kA/cm^2}$ process. In the simulations shown in Fig. 3b, the 8-bit RCAs for $\beta_\mathrm{c} \approx 889$ operated beyond the estimated $f_{\mathrm{max}}$, although some plasma oscillations occurred.

## Measurement setup

During experiments, the circuits were immersed in liquid helium at 4.2 K using a low-frequency dipping probe with multiple magnetic shields. The excitation currents ($I_{\mathrm{x1}}$ and $I_{\mathrm{x2}}$) were generated by a function generator (Tektronix, AFG3152C). The input currents applied to the quasi-reversible logic gates were generated by a pattern generator (Tektronix, DG2020A), and those applied to the 8-bit RCA and 1-bit microprocessor were generated by a pattern generator (Moving Pixel, PG3ACAB-B). The output voltages of the quasi-reversible logic gates were amplified by 40 dB via low-noise amplifiers (Stanford Research Systems, SR560) at room temperature, and those of the 8-bit RCA and 1-bit microprocessor were amplified by 40 dB via low-noise amplifiers (NF, CMP60116-1) at room temperature. The signals from the quasi-reversible logic gates were observed by oscilloscopes (Agilent, DSO5014A), and those from the 8-bit RCA and 1-bit microprocessor were observed by an oscilloscope (Yokogawa, DL850E).

### Sorting program

Extended Data Table 1 describes the details of the descending-order sorting program demonstrated in Fig. 4c, clarifying the correspondence between MIPS-style and SUBNEG instructions. A SUBNEG instruction is represented by “subneg rd, rs,” which writes $\mathrm{rd} \oplus \mathrm{rs}$ to rd and generates $\mathrm{NIA}[0] = \overline{\mathrm{rd}} \cdot \mathrm{rs}$. Extended Data Table 2 describes the instruction memory layout for the sorting program. In the experiments, the instruction memory and NIA buffers were emulated by the pattern generator, i.e., the pattern generator applied AddrA and AddrB to the register file in the predetermined order described in Extended Data Table 1, and A, B, and NIA[0] were observed by the oscilloscope to verify the operations of the register file and ALU.

## Data availability

The data that support the findings of this study are available from the corresponding authors upon reasonable request.

## Acknowledgements

The present study was supported by JSPS KAKENHI (Grant Nos. JP18H01493, JP19H05614, JP20J20495, and JP24H00311) and JST PRESTO (No. JPMJPR1528). The circuits were fabricated in the Clean Room for Analog-digital superconductiVITY (CRAVITY) at AIST. The authors would like to thank C. L. Ayala for helpful advice on processor and program design.

## Author contributions

T.Y. designed the circuits and performed the numerical simulations and experiments. N.Y. supported theoretical aspects and contributed to project administration. N.T. conceived the idea and supervised the research project. N.T. and T.Y. wrote the manuscript with contributions from all authors.

## Competing interests

The authors declare no competing interests.

**Extended Data Table 1  Descending-order sorting program (r0: zero register; r1: one register; r2 through r7: temporary registers)**

| Stage | Label | MIPS-style instruction | SUBNEG instruction | A | B | $A \oplus B$ | r2–r7 | $\overline{A} \cdot B$ | NIA[6:0] |
|---|---|---|---|---|---|---|---|---|---|
| I | start | move r5, r0 | subneg r5, r5 | 0 | 0 | 0 | 000000 | 0 | 0000010 |
| | | move r6, r0 | subneg r6, r6 | 0 | 0 | 0 | 000000 | 0 | 0000100 |
| | | move r7, r1 | subneg r7, r7 | 0 | 0 | 0 | 000000 | 0 | 0000110 |
| | | | subneg r7, r1 | 0 | 1 | 1 | 000001 | 1 | 0001001 |
| | | | subneg r0, r0 | 0 | 0 | 0 | 000001 | 0 | 0001000 |
| II | comp_r5r6 | move r4, r0 | subneg r4, r4 | 0 | 0 | 0 | 000001 | 0 | 0001010 |
| | | move r2, r5 | subneg r2, r2 | 0 | 0 | 0 | 000001 | 0 | 0001100 |
| | | | subneg r2, r5 | 0 | 0 | 0 | 000001 | 0 | 0001110 |
| | | move r3, r6 | subneg r3, r3 | 0 | 0 | 0 | 000001 | 0 | 0010000 |
| | | | subneg r3, r6 | 0 | 0 | 0 | 000001 | 0 | 0010010 |
| | | slt r2, r2, r3 | subneg r2, r3 | 0 | 0 | 0 | 000001 | 0 | 0010100 |
| | | | subneg r2, r2 | 0 | 0 | 0 | 000001 | 0 | 0010110 |
| | | blt r0, r2, swap_r5r6 | subneg r0, r2 | 0 | 0 | 0 | 000001 | 0 | 0011000 |
| | | | subneg r0, r0 | 0 | 0 | 0 | 000001 | 0 | 0011010 |
| III | comp_r6r7_1 | move r2, r6 | subneg r2, r2 | 0 | 0 | 0 | 000001 | 0 | 0011100 |
| | | | subneg r2, r6 | 0 | 0 | 0 | 000001 | 0 | 0011110 |
| | | move r3, r7 | subneg r3, r3 | 0 | 0 | 0 | 000001 | 0 | 0100000 |
| | | | subneg r3, r7 | 0 | 1 | 1 | 010001 | 1 | 0100011 |
| | | | subneg r0, r0 | 0 | 0 | 0 | 010001 | 0 | 0100010 |
| | | slt r2, r2, r3 | subneg r2, r3 | 0 | 1 | 1 | 110001 | 1 | 0100101 |
| | | | subneg r0, r0 | 0 | 0 | 0 | 110001 | 0 | 0100110 |
| | | blt r0, r2, swap_r6r7 | subneg r0, r2 | 0 | 1 | 1 | 110001 | 1 | 0101001 |
| | | | subneg r0, r0 | 0 | 0 | 0 | 110001 | 0 | 1011010 |
| IV | swap_r6r7 | move r4, r1 | subneg r4, r4 | 0 | 0 | 0 | 110001 | 0 | 1011100 |
| | | | subneg r4, r1 | 0 | 1 | 1 | 111001 | 1 | 1011111 |
| | | | subneg r0, r0 | 0 | 0 | 0 | 111001 | 0 | 1011110 |
| | | move r2, r6 | subneg r2, r2 | 1 | 1 | 0 | 011001 | 0 | 1100000 |
| | | | subneg r2, r6 | 0 | 0 | 0 | 011001 | 0 | 1100010 |
| | | move r6, r7 | subneg r6, r6 | 0 | 0 | 0 | 011001 | 0 | 1100100 |
| | | | subneg r6, r7 | 0 | 1 | 1 | 011011 | 1 | 1100111 |
| | | | subneg r0, r0 | 0 | 0 | 0 | 011011 | 0 | 1100110 |
| | | move r7, r2 | subneg r7, r7 | 1 | 1 | 0 | 011010 | 0 | 1101000 |
| | | | subneg r7, r2 | 0 | 0 | 0 | 011010 | 0 | 1101010 |
| | | blt r0, r4, comp_r5r6 | subneg r0, r4 | 0 | 1 | 1 | 011010 | 1 | 1101101 |
| | | | subneg r0, r0 | 0 | 0 | 0 | 011010 | 0 | 0001000 |
| V | comp_r5r6 | move r4, r0 | subneg r4, r4 | 1 | 1 | 0 | 010010 | 0 | 0001010 |
| | | move r2, r5 | subneg r2, r2 | 0 | 0 | 0 | 010010 | 0 | 0001100 |
| | | | subneg r2, r5 | 0 | 0 | 0 | 010010 | 0 | 0001110 |
| | | move r3, r6 | subneg r3, r3 | 1 | 1 | 0 | 000010 | 0 | 0010000 |
| | | | subneg r3, r6 | 0 | 1 | 1 | 010010 | 1 | 0010011 |
| | | | subneg r0, r0 | 0 | 0 | 0 | 010010 | 0 | 0010010 |
| | | slt r2, r2, r3 | subneg r2, r3 | 0 | 1 | 1 | 110010 | 1 | 0010101 |
| | | | subneg r0, r0 | 0 | 0 | 0 | 110010 | 0 | 0010110 |
| | | blt r0, r2, swap_r5r6 | subneg r0, r2 | 0 | 1 | 1 | 110010 | 1 | 0011001 |
| | | | subneg r0, r0 | 0 | 0 | 0 | 110010 | 0 | 0110110 |
| VI | swap_r5r6 | move r4, r1 | subneg r4, r4 | 0 | 0 | 0 | 110010 | 0 | 0111000 |
| | | | subneg r4, r1 | 0 | 1 | 1 | 111010 | 1 | 0111011 |
| | | | subneg r0, r0 | 0 | 0 | 0 | 111010 | 0 | 0111010 |
| | | move r2, r5 | subneg r2, r2 | 1 | 1 | 0 | 011010 | 0 | 0111100 |
| | | | subneg r2, r5 | 0 | 0 | 0 | 011010 | 0 | 0111110 |
| | | move r5, r6 | subneg r5, r5 | 0 | 0 | 0 | 011010 | 0 | 1000000 |
| | | | subneg r5, r6 | 0 | 1 | 1 | 011110 | 1 | 1000011 |
| | | | subneg r0, r0 | 0 | 0 | 0 | 011110 | 0 | 1000010 |
| | | move r6, r2 | subneg r6, r6 | 1 | 1 | 0 | 011100 | 0 | 1000100 |
| | | | subneg r6, r2 | 0 | 0 | 0 | 011100 | 0 | 1000110 |
| VII | comp_r6r7_2 | move r2, r6 | subneg r2, r2 | 0 | 0 | 0 | 011100 | 0 | 1001000 |
| | | | subneg r2, r6 | 0 | 0 | 0 | 011100 | 0 | 1001010 |
| | | move r3, r7 | subneg r3, r3 | 1 | 1 | 0 | 001100 | 0 | 1001100 |
| | | | subneg r3, r7 | 0 | 0 | 0 | 001100 | 0 | 1001110 |
| | | slt r2, r2, r3 | subneg r2, r3 | 0 | 0 | 0 | 001100 | 0 | 1010000 |
| | | | subneg r2, r2 | 0 | 0 | 0 | 001100 | 0 | 1010010 |
| | | blt r0, r2, swap_r6r7 | subneg r0, r2 | 0 | 0 | 0 | 001100 | 0 | 1010100 |
| | | | subneg r0, r0 | 0 | 0 | 0 | 001100 | 0 | 1010110 |
| | | blt r0, r4, comp_r5r6 | subneg r0, r4 | 0 | 1 | 1 | 001100 | 1 | 1011001 |
| | | | subneg r0, r0 | 0 | 0 | 0 | 001100 | 0 | 0001000 |
| VIII | comp_r5r6 | move r4, r0 | subneg r4, r4 | 1 | 1 | 0 | 000100 | 0 | 0001010 |
| | | move r2, r5 | subneg r2, r2 | 0 | 0 | 0 | 000100 | 0 | 0001100 |
| | | | subneg r2, r5 | 0 | 1 | 1 | 100100 | 1 | 0001111 |
| | | | subneg r0, r0 | 0 | 0 | 0 | 100100 | 0 | 0001110 |
| | | move r3, r6 | subneg r3, r3 | 0 | 0 | 0 | 100100 | 0 | 0010000 |
| | | | subneg r3, r6 | 0 | 0 | 0 | 100100 | 0 | 0010010 |
| | | slt r2, r2, r3 | subneg r2, r3 | 1 | 0 | 1 | 100100 | 0 | 0010100 |
| | | | subneg r2, r2 | 1 | 1 | 0 | 000100 | 0 | 0010110 |
| | | blt r0, r2, swap_r5r6 | subneg r0, r2 | 0 | 0 | 0 | 000100 | 0 | 0011000 |
| | | | subneg r0, r0 | 0 | 0 | 0 | 000100 | 0 | 0011010 |
| IX | comp_r6r7_1 | move r2, r6 | subneg r2, r2 | 0 | 0 | 0 | 000100 | 0 | 0011100 |
| | | | subneg r2, r6 | 0 | 0 | 0 | 000100 | 0 | 0011110 |
| | | move r3, r7 | subneg r3, r3 | 0 | 0 | 0 | 000100 | 0 | 0100000 |
| | | | subneg r3, r7 | 0 | 0 | 0 | 000100 | 0 | 0100010 |
| | | slt r2, r2, r3 | subneg r2, r3 | 0 | 0 | 0 | 000100 | 0 | 0100100 |
| | | | subneg r2, r2 | 0 | 0 | 0 | 000100 | 0 | 0100110 |
| | | blt r0, r2, swap_r6r7 | subneg r0, r2 | 0 | 0 | 0 | 000100 | 0 | 0101000 |
| | | | subneg r0, r0 | 0 | 0 | 0 | 000100 | 0 | 0101010 |
| | | blt r0, r4, comp_r5r6 | subneg r0, r4 | 0 | 0 | 0 | 000100 | 0 | 0101100 |
| | | | subneg r0, r0 | 0 | 0 | 0 | 000100 | 0 | 0101110 |
| X | end | move r5, r5 | subneg r5, r0 | 1 | 0 | 1 | 000100 | 0 | 0110000 |
| | | move r6, r6 | subneg r6, r0 | 0 | 0 | 0 | 000100 | 0 | 0110010 |
| | | move r7, r7 | subneg r7, r0 | 0 | 0 | 0 | 000100 | 0 | 0110100 |

**Extended Data Table 2  Instruction memory layout (r0: zero register; r1: one register; r2 through r7: temporary registers)**

| Address[6:0] | Label | Instruction | NIA[6:1] | Description |
|---|---|---|---|---|
| 0000000 | start | subneg r5, r5 | 000001 | Write 0 to r5 and add +2 to NIA. |
| 0000001 | | | | |
| 0000010 | | subneg r6, r6 | 000010 | Write 0 to r6 and add +2 to NIA. |
| 0000011 | | | | |
| 0000100 | | subneg r7, r7 | 000011 | Write 0 to r7 and add +2 to NIA. |
| 0000101 | | | | |
| 0000110 | | subneg r7, r1 | 000100 | Write 1 to r7 and add +3 to NIA. |
| 0000111 | | | | |
| 0001000 | comp_r5r6 | subneg r4, r4 | 000101 | Write 0 to r4 (flag) and add +2 to NIA. |
| 0001001 | | subneg r0, r0 | 000100 | Add −1 to NIA. |
| 0001010 | | subneg r2, r2 | 000110 | Write 0 to r2 and add +2 to NIA. |
| 0001011 | | | | |
| 0001100 | | subneg r2, r5 | 000111 | Copy r5 to r2. If r5 = 1, add +3 to NIA; otherwise, add +2 to NIA. |
| 0001101 | | | | |
| 0001110 | | subneg r3, r3 | 001000 | Write 0 to r3 and add +2 to NIA. |
| 0001111 | | subneg r0, r0 | 000111 | Add −1 to NIA. |
| 0010000 | | subneg r3, r6 | 001001 | Copy r6 to r3. If r6 = 1, add +3 to NIA; otherwise, add +2 to NIA. |
| 0010001 | | | | |
| 0010010 | | subneg r2, r3 | 001010 | If r2 < r3, write 1 to r2 and add +3 to NIA; otherwise, write r2 XOR r3 to r2 and add +2 to NIA. |
| 0010011 | | subneg r0, r0 | 001001 | Add −1 to NIA. |
| 0010100 | | subneg r2, r2 | 001011 | Write 0 to r2 and add +2 to NIA. |
| 0010101 | | subneg r0, r0 | 001011 | Add +1 to NIA. |
| 0010110 | | subneg r0, r2 | 001100 | If r2 = 1, add +3 to NIA; otherwise, add +2 to NIA. |
| 0010111 | | | | |
| 0011000 | | subneg r0, r0 | 001101 | Add +2 to NIA. |
| 0011001 | | subneg r0, r0 | 011011 | Jump to swap_r5r6. |
| 0011010 | comp_r6r7_1 | subneg r2, r2 | 001110 | Write 0 to r2 and add +2 to NIA. |
| 0011011 | | | | |
| 0011100 | | subneg r2, r6 | 001111 | Copy r6 to r2. If r6 = 1, add +3 to NIA; otherwise, add +2 to NIA. |
| 0011101 | | | | |
| 0011110 | | subneg r3, r3 | 010000 | Write 0 to r3 and add +2 to NIA. |
| 0011111 | | subneg r0, r0 | 001111 | Add −1 to NIA. |
| 0100000 | | subneg r3, r7 | 010001 | Copy r7 to r3. If r7 = 1, add +3 to NIA; otherwise, add +2 to NIA. |
| 0100001 | | | | |
| 0100010 | | subneg r2, r3 | 010010 | If r2 < r3, write 1 to r2 and add +3 to NIA; otherwise, write r2 XOR r3 to r2 and add +2 to NIA. |
| 0100011 | | subneg r0, r0 | 010001 | Add −1 to NIA. |
| 0100100 | | subneg r2, r2 | 010011 | Write 0 to r2 and add +2 to NIA. |
| 0100101 | | subneg r0, r0 | 010011 | Add +1 to NIA. |
| 0100110 | | subneg r0, r2 | 010100 | If r2 = 1, add +3 to NIA; otherwise, add +2 to NIA. |
| 0100111 | | | | |
| 0101000 | | subneg r0, r0 | 010101 | Add +2 to NIA. |
| 0101001 | | subneg r0, r0 | 101101 | Jump to swap_r6r7. |
| 0101010 | | subneg r0, r4 | 010110 | If r4 = 1, add +3 to NIA; otherwise, add +2 to NIA. |
| 0101011 | | | | |
| 0101100 | | subneg r0, r0 | 010111 | Add +2 to NIA. |
| 0101101 | | subneg r0, r0 | 000100 | Jump to comp_r5r6. |
| 0101110 | end | subneg r5, r0 | 011000 | Output r5 at port A and add +2 to NIA. |
| 0101111 | | | | |
| 0110000 | | subneg r6, r0 | 011001 | Output r6 at port A and add +2 to NIA. |
| 0110001 | | | | |
| 0110010 | | subneg r7, r0 | 011010 | Output r7 at port A and add +2 to NIA. |
| 0110011 | | | | |
| 0110100 | | | | |
| 0110101 | | | | |
| 0110110 | swap_r5r6 | subneg r4, r4 | 011100 | Write 0 to r4 and add +2 to NIA. |
| 0110111 | | | | |
| 0111000 | | subneg r4, r1 | 011101 | Write 1 to r4 and add +3 to NIA. |
| 0111001 | | | | |
| 0111010 | | subneg r2, r2 | 011110 | Write 0 to r2 and add +2 to NIA. |
| 0111011 | | subneg r0, r0 | 011101 | Add −1 to NIA. |
| 0111100 | | subneg r2, r5 | 011111 | Copy r5 to r2 and add +2 to NIA. |
| 0111101 | | | | |
| 0111110 | | subneg r5, r5 | 100000 | Write 0 to r5 and add +2 to NIA. |
| 0111111 | | | | |
| 1000000 | | subneg r5, r6 | 100001 | Copy r6 to r5 and add +3 to NIA. |
| 1000001 | | | | |
| 1000010 | | subneg r6, r6 | 100010 | Write 0 to r6 and add +2 to NIA. |
| 1000011 | | subneg r0, r0 | 100001 | Add −1 to NIA. |
| 1000100 | | subneg r6, r2 | 100011 | Copy r2 to r6 and add +2 to NIA. |
| 1000101 | | | | |
| 1000110 | comp_r6r7_2 | subneg r2, r2 | 100100 | Write 0 to r2 and add +2 to NIA. |
| 1000111 | | | | |
| 1001000 | | subneg r2, r6 | 100101 | Copy r6 to r2. If r6 = 1, add +3 to NIA; otherwise, add +2 to NIA. |
| 1001001 | | | | |
| 1001010 | | subneg r3, r3 | 100110 | Write 0 to r3 and add +2 to NIA. |
| 1001011 | | subneg r0, r0 | 100101 | Add −1 to NIA. |
| 1001100 | | subneg r3, r7 | 100111 | Copy r7 to r3. If r7 = 1, add +3 to NIA; otherwise, add +2 to NIA. |
| 1001101 | | | | |
| 1001110 | | subneg r2, r3 | 101000 | If r2 < r3, write 1 to r2 and add +3 to NIA; otherwise, write r2 XOR r3 to r2 and add +2 to NIA. |
| 1001111 | | subneg r0, r0 | 100111 | Add −1 to NIA. |
| 1010000 | | subneg r2, r2 | 101001 | Write 0 to r2 and add +2 to NIA. |
| 1010001 | | subneg r0, r0 | 101001 | Add +1 to NIA. |
| 1010010 | | subneg r0, r2 | 101010 | If r2 = 1, add +3 to NIA; otherwise, add +2 to NIA. |
| 1010011 | | | | |
| 1010100 | | subneg r0, r0 | 101011 | Add +2 to NIA. |
| 1010101 | | subneg r0, r0 | 101101 | Jump to swap_r6r7. |
| 1010110 | | subneg r0, r4 | 101100 | Since r4 = 1, add +3 to NIA. |
| 1010111 | | | | |
| 1011000 | | | | |
| 1011001 | | subneg r0, r0 | 000100 | Jump to comp_r5r6. |
| 1011010 | swap_r6r7 | subneg r4, r4 | 101110 | Write 0 to r4 and add +2 to NIA. |
| 1011011 | | | | |
| 1011100 | | subneg r4, r1 | 101111 | Write 1 to r4 and add +3 to NIA. |
| 1011101 | | | | |
| 1011110 | | subneg r2, r2 | 110000 | Write 0 to r2 and add +2 to NIA. |
| 1011111 | | subneg r0, r0 | 101111 | Add −1 to NIA. |
| 1100000 | | subneg r2, r6 | 110001 | Copy r6 to r2 and add +2 to NIA. |
| 1100001 | | | | |
| 1100010 | | subneg r6, r6 | 110010 | Write 0 to r6 and add +2 to NIA. |
| 1100011 | | | | |
| 1100100 | | subneg r6, r7 | 110011 | Copy r7 to r6 and add +3 to NIA. |
| 1100101 | | | | |
| 1100110 | | subneg r7, r7 | 110100 | Write 0 to r7 and add +2 to NIA. |
| 1100111 | | subneg r0, r0 | 110011 | Add −1 to NIA. |
| 1101000 | | subneg r7, r2 | 110101 | Copy r2 to r7 and add +2 to NIA. |
| 1101001 | | | | |
| 1101010 | | subneg r0, r4 | 110110 | Since r4 = 1, add +3 to NIA. |
| 1101011 | | | | |
| 1101100 | | | | |
| 1101101 | | subneg r0, r0 | 000100 | Jump to comp_r5r6. |